\documentclass[11pt,reqno]{amsart}

\usepackage[margin=1in]{geometry}
\usepackage{amsmath,amssymb,amsthm}
\usepackage{booktabs,needspace}
\usepackage{enumitem}
\usepackage[T1]{fontenc}
\usepackage{lmodern}
\usepackage[expansion=false]{microtype}
\allowdisplaybreaks[1]
\pdftrailerid{}
\usepackage{xcolor}
\usepackage[colorlinks=true,linkcolor=blue!60!black,citecolor=blue!60!black,urlcolor=blue!60!black]{hyperref}

\hypersetup{pdftitle={Two-element replacements in Conway-Guy sets. Exact windows, first collisions and local rigidity},pdfauthor={Le Shen}}
\newtheorem{theorem}{Theorem}[section]
\newtheorem{lemma}[theorem]{Lemma}
\newtheorem{corollary}[theorem]{Corollary}
\newtheorem{proposition}[theorem]{Proposition}
\theoremstyle{definition}
\newtheorem{definition}[theorem]{Definition}
\theoremstyle{remark}
\newtheorem{remark}[theorem]{Remark}
\newtheorem{observation}[theorem]{Observation}

\newcommand{\N}{\mathbb{N}}
\newcommand{\Z}{\mathbb{Z}}
\newcommand{\lean}[1]{\texttt{#1}}

\title[Conway--Guy replacements and first collisions]{Two-element replacements in Conway--Guy sets\\
Exact windows, first collisions and local rigidity}
\author{Le Shen}
\address{School of Ocean Science and Engineering, Shanghai Maritime University, Shanghai, China}
\date{December 14, 2026}

\begin{document}
\begin{abstract}
Henry Chan Jung constructed two-element replacements of the Conway--Guy sets that preserve the sum of the deleted pair. We determine exactly when each replacement has distinct subset sums. Write $K_m=\binom{m+4}{2}$, $N_1=20$ and $N_m=K_{m+1}+4$ for $m\ge2$. For index $m\ge1$ the replacement is positive from dimension $K_m$ and sum-distinct precisely for $K_m\le n<N_m$ in that domain. Its maximum lies below the sum of the two smallest seed elements from $K_m+3$ onward. The resulting intervals cover every $n\ge13$.

We exclude earlier collisions by descending through triangular blocks while controlling the direction of exceptional steps in a signed path. At the first collision a recursion on the last block gives a ballot count of all equal-sum pairs, refined by subset sizes and intersection. Under the strict height bound we also classify extensions that retain the largest $n-2$ elements of the seed. At $n=11$ we classify all sum-distinct sets with at least nine entries retained and maximum at most $718$. The proofs are formalized in Lean~4.
\end{abstract}
\maketitle

\section{Two choices of the retained core}\label{sec:intro}

A finite set of positive integers is \emph{sum-distinct} if different subsets have different sums. We study a local question. Starting with a sum-distinct set, which two entries can one change while keeping the largest entry below the sum of the two smallest original entries? For Conway--Guy sets, the answer depends sharply on which entries one removes. For $n\ge5$, deleting the two smallest leaves at most one alternative, and only at triangular transitions. Deleting the largest and third largest allows a different sum-distinct set in every dimension $n\ge13$.

\subsection{The seed and the comparison height}
Put $T_j=j(j+1)/2$. The Conway--Guy sequence \cite{ConwayGuy1968,OEIS-A005318} starts with $u_0=0$, $u_1=1$ and satisfies
\begin{equation}\label{eq:cg-rec}
 u_n=2u_{n-1}-u_{p(n)},\qquad
 p(n)=n-r(n),\qquad r(n)=1+\operatorname{round}\sqrt{2(n-1)}
 \quad(n\ge2).
\end{equation}
Equivalently $r(n)$ is the integer $s\ge2$ for which
\begin{equation}\label{eq:tri-range}
 \tau(s)\le n<\tau(s+1),\qquad \tau(s)=T_{s-2}+2.
\end{equation}
Indeed the two half-integer cutoffs for the square root give precisely these integer endpoints. Thus $p(n+1)-p(n)$ is zero or one. The first terms are
\[
 0,1,2,4,7,13,24,44,84,161,309,594,1164,2284,\ldots
\]
Write $S_n=\{u_n-u_i:0\le i<n\}=\{a_0(n)<\cdots<a_{n-1}(n)\}$, where $a_i(n)=u_n-u_{n-1-i}$. Bohman \cite{Bohman1996} proved that $S_n$ is sum-distinct. We call $S_n$ the seed, and call the largest entry of a set its height. The comparison height is
\[
 B_n=a_0(n)+a_1(n)=2u_n-u_{n-1}-u_{n-2}.
\]
Let $\Sigma(C)$ be the set of subset sums of $C$ and $D(C)=\Sigma(C)-\Sigma(C)$. For a sum-distinct core $C$, the subset sums after adjoining $0<x<y$ form four translates of $\Sigma(C)$ by $0,x,y,x+y$. These are pairwise disjoint exactly when
\begin{equation}\label{eq:four}
 x,\ y,\ y-x,\ x+y\ \notin D(C).
\end{equation}
The test includes the possibility that an inserted value repeats a core entry.

\subsection{Jung's family and its two windows}
Henry Chan Jung \cite{Jung} answered the question in \cite[\S5(1)]{ShenV1} by changing the deleted pair. Put $K_m=T_{m+3}$ for $m\ge0$ and, for $m\ge1$, set
\begin{equation}\label{eq:family}
\begin{aligned}
 C&=S_n\setminus\{u_n,u_n-2\}, & \delta_m&=u_{K_m}-24,\\
 x&=u_n-\delta_m, & y&=u_n-2+\delta_m,\\
 J_{m,n}&=C\cup\{x,y\}, & G&=y-x=2u_{K_m}-50 .
\end{aligned}
\end{equation}
Here $n\ge3$. Since $x+y$ equals the sum of the deleted pair, Bohman's theorem eliminates the fourth test in \eqref{eq:four}. Define
\[
 E_m=K_m+3,\qquad N_1=20,\qquad N_m=K_{m+1}+4\quad(m\ge2).
\]

\begin{theorem}[Exact windows]\label{thm:windows}
Fix $m\ge1$. The two insertions are both positive exactly for $n\ge K_m$. On this domain $J_{m,n}$ has $n$ elements, shares exactly $n-2$ with $S_n$, and has maximum $y>u_n$. Moreover
\begin{align*}
 J_{m,n}\ \text{is sum-distinct}
 &\iff K_m\le n<N_m,\\
 J_{m,n}\ \text{is sum-distinct and }y<B_n
 &\iff E_m\le n<N_m .
\end{align*}
The height inequality alone holds precisely for $n\ge E_m$.
\end{theorem}

Jung proved the height test and constructed a collision for every $n\ge N_m$. He verified the five intervals starting at $E_1,\ldots,E_5$ by exact computation \cite[Theorem~1 and \S4]{Jung}. The new exclusion runs from the first positive insertion through $N_m-1$ for every $m$. In particular the first three positive dimensions for each offset are sum-distinct even though they miss the strict height test. Section~\ref{sec:entry} gives the height and persistence arguments. Section~\ref{sec:descent} proves the exclusion.

\begin{corollary}[Coverage and minimum within the family]\label{cor:cover}
Every $n\ge13$ admits a sum-distinct $J_{m,n}$ with $u_n<\max J_{m,n}<B_n$. Among such rows the least height is attained at
\[
 m_*(n)=\min\{m\ge1:n<N_m\}.
\]
\end{corollary}
\begin{proof}
The first two intervals $[E_m,N_m)$ meet at $18,19$. For $m\ge2$ one has $N_m=E_{m+1}+1$, so consecutive intervals share just $E_{m+1}$ and nonconsecutive intervals are disjoint. They start at $13$ and cover all subsequent integers. If $m_*>1$, then $n\ge N_{m_*-1}\ge E_{m_*}$. For $m_*=1$ use $n\ge13$. Finally $y$ increases strictly with $m$ at fixed $n$.
\end{proof}

\begin{center}
\small
\begin{tabular}{@{}rrrrrrrrr@{}}
\toprule
$m$ & 1 & 2 & 3 & 4 & 5 & 6 & 7 & 8\\
\midrule
First positive $K_m$ &10&15&21&28&36&45&55&66\\
First below $B_n$ &13&18&24&31&39&48&58&69\\
First collision $N_m$ &20&25&32&40&49&59&70&82\\
\bottomrule
\end{tabular}
\end{center}

\subsection{Counting the first failures}
Let $D_m$ be the number of unordered pairs of different subsets of $J_{m,N_m}$ with equal sums. The two subsets may intersect. At $m=1$ there are two pairs. For $m\ge2$ put $t=m-2$ and
\[
 F_c(t)=\binom{2t+c}{t}-\binom{2t+c}{t-2},
 \qquad \binom{a}{b}=0\quad\text{if }b<0\text{ or }b>a .
\]
Theorem~\ref{thm:first-counts} gives
\[
 \boxed{\displaystyle D_m=2^{T_m-3}(4F_1(t)+5F_2(t)).}
\]
There are exactly $D_m$ repeated sums, each with two representations. Removing common elements leaves $F_1(t)+2F_2(t)$ distinct disjoint pairs. The proof identifies the last nonzero sign in successive triangular blocks. Its admissible positions encode a lattice path, and reflection counts the paths. The number of unused indices then determines the full distribution by intersection size.

\subsection{Scope and related work}
Let $f(n)$ be the minimum height over all sum-distinct sets of $n$ positive integers \cite{OEIS-A276661,OEIS-A201052}. The uniform lower bound $f(n)\gg 2^n$ in Erd\H{o}s Problem~\#1 \cite{Bloom-E1} has been disproved. Adamczewski and Bloom \cite[Appendix~B.1, Theorem~1]{AB} report that for every $\varepsilon>0$ there are arbitrarily large $n$ with $f(n)\le\varepsilon 2^n$. The local problem fixes the seed and a lower bound on overlap. For finite $n$, Dubroff, Fox and Xu \cite{DFX2021} obtained $f(n)\ge\binom{n}{\lfloor n/2\rfloor}$. Costa and Della Fiore \cite{CostaDellaFiore2026} strengthened this to
\[
 f(n)\ge\sum_{j=0}^{n-1}\binom{j}{\lfloor j/2\rfloor}.
\]
At $n=11$ this gives $526\le f(11)\le594$ using the seed for the upper bound. Notik \cite{Notik2026} proved optimality of each Conway--Guy set and of Bohman's two families within their respective chambers, which fix the ordering of the subset sums. Our replacements can change that ordering. The minimum in Corollary~\ref{cor:cover} ranges over Jung's offsets satisfying both tests. It gives no unrestricted minimum.

Theorem~\ref{thm:dichotomy} treats the fixed upper tail. At $n=11$, Theorems~\ref{thm:class718} and~\ref{thm:seven} give fifteen non-seed sets of height at most $718$ with at least nine entries retained, and two sets of height exactly $718$ with exactly seven retained. Theorem~\ref{thm:jung} gives Jung's local minimum $2567$ at $n=13$ when at most two entries change.

\section{Height entry and persistent collisions}\label{sec:entry}

\subsection{The two left endpoints}
The recurrence gives $u_{i+1}\ge3u_i/2$ for $i\ge1$. The first two cases are direct. Subsequently $p(i+1)\le i-2$, so induction gives $u_{p(i+1)}\le4u_i/9$. Write $k=K_m$, $a=K_{m-1}$. Since $k\ge10$ and $u_9=161$, we get $u_{k-1}<\delta_m<u_k$. Thus $x$ first becomes positive at $k$, and cannot coincide with any seed element. The other insertion exceeds $u_n$. In Lean the subtraction defining $x$ is natural subtraction, so $x=0$ below $k$. For the integer formula \eqref{eq:family} one has $x<0$ there. The positive domain is the same.

For the height test of Jung \cite[\S2]{Jung}, put $W_n=u_n-u_{n-1}-u_{n-2}$. Then $y<B_n$ iff $W_n>u_k-26$. For $n\ge3$,
\[
 W_{n+1}-W_n=u_{n-2}-u_{p(n+1)}\ge0 .
\]
The guides $p(k+1),p(k+2),p(k+3)$ are $a,a,a+1$, respectively. Hence
\[
 W_{k+2}=u_k-2u_a\le u_k-48,\qquad
 W_{k+3}=2u_k-2u_a-u_{a+1}>u_k.
\]
For the strict inequality use $k\ge a+4$ and $(3/2)^3u_{a+1}>2u_a+u_{a+1}$. This proves the entry law. The same repeated guide yields $u_{k+1}-u_k=u_k-u_a$, explaining Jung's telescoping offset $\sum_{j=1}^m(u_{K_j+1}-u_{K_j})=u_{K_m}-u_6$.

\subsection{A signed witness through a repeated guide}\label{sec:propagate}
We give the induction used to formalize Jung's persistence theorem \cite[\S3]{Jung}. At dimension $n$, let $q_n=p(n+1)$, the index used for the next update. This is the guide denoted by $p(n)$ in Jung's indexing. A word $f_0,\ldots,f_{n-1}$ on $\{-1,0,1\}$ with $f_0=f_2=0$ gives a collision if
\begin{equation}\label{eq:witness}
 \sum_{i<n}f_i=1,\qquad \sum_{i<n} f_i u_i-u_n=G .
\end{equation}
Indeed the signed sum of the core entries is $-G=x-y$. Adjoin $y$ to the positive side and $x$ to the negative side.

At $m=1$, $n=20$, Jung's witness takes value $-1$ at $1,4,6,7,8,10,11,12$, value $+1$ at $5,9,13,14,\ldots,19$, and zero elsewhere. Direct substitution gives $G=568$. Keep all signs strictly above $q_n$ equal to $+1$ and require $f_{q_n}=0$ when $q_n=p(n)$, $+1$ otherwise. Subtract one at $q_n$ and append $+1$. The change in the second expression in \eqref{eq:witness} is $2u_n-u_{q_n}-u_{n+1}=0$. When the next guide advances, the new pivot lies in the positive tail. When it repeats, the old pivot was $+1$ and has just become zero, since the guide cannot repeat on two successive steps. The two omitted positions stay zero.

For completeness, the Lean induction also passes from one offset to the next. Let $k=K_{m+1}$ and $l=K_{m+2}$. Starting at $N_m$, advance to $l+2$ and perform two more updates. The pivots $k+1,k+2$ both become zero, and the new pivot is $k+3$. Put $-1,+1$ at those two zeros, respectively. The sum of the signs stays fixed and the increment in the weighted sum is
\[
 u_{k+2}-u_{k+1}=2(u_k-u_{K_m}) .
\]
This gives \eqref{eq:witness} for $m+1$ at $l+4=N_{m+1}$. Induction supplies all starting words, and the update then gives a collision in every dimension $n\ge N_m$. The remaining task is to exclude \emph{every} collision in earlier positive dimensions, including those with a different coefficient sum.

\section{Excluding earlier collisions}\label{sec:descent}

\Needspace{6\baselineskip}
\begin{theorem}\label{thm:no-early}
For $m\ge1$ and $K_m\le n<N_m$, the set $J_{m,n}$ consists of $n$
distinct positive integers and is sum-distinct.
\end{theorem}

Write $r=m+3$, $H=T_{r-1}$, $K=T_r$, $L=T_{r+1}$.
The retained indices below $q$ form $I_q=[0,q)\setminus\{0,2\}$. Put
\[
 U(q)=\sum_{i<q}u_i,\qquad P(q)=\sum_{i\in I_q}u_i,\qquad E(q)=P(q)-u_q .
\]
For $n\ge K$ we have $x\ge24$ and $y>u_n$. By Bohman's theorem
\cite{Bohman1996} the retained entries are sum-distinct, and their subset
sums cannot differ by $x+y=u_n+(u_n-2)$. Thus it suffices to exclude
the three differences $x,y,G$. This also excludes equality of a new
entry with a retained one.

A difference has the form $b u_n-M$ with
$b=\sum_{I_n} f_i$, $M=\sum_{I_n} f_i u_i$ and $f_i\in\{-1,0,1\}$.
Extend $f$ by zero. Each test gives a row $a$ of weight $W=\sum a_i u_i$
and coefficient sum $B=\sum a_i$. With $\mathbf e_i$ a unit vector,
\begin{equation}\label{eq:virtual}
\begin{array}{c|l|r@{,\ }r}
 b u_n-M & a & \multicolumn{2}{c}{(W,B)}\\ \hline
 -G & f-b\mathbf e_n-2\mathbf e_K & -50&-2\\
 x & f+(1-b)\mathbf e_n-\mathbf e_K & -24&0\\
 y & -f+(b-1)\mathbf e_n-\mathbf e_K & -26&-2
\end{array}
\end{equation}
Denote these three pairs by $\mathcal R$. For induction and reflection use
\[
 \mathcal A=\pm\bigl(\{(24,0),(26,2)\}\cup
 \{(50,B): B\in\{-4,-2,0,2,4\}\}\bigr).
\]

\subsection{A cut preserving weight and coefficient sum}
For an integer path $v_1,\ldots,v_t$ put $d_i=u_i-u_{i-1}$,
$\Delta_i=v_i-v_{i+1}$ for $i<t$, and $W(v)=\sum_{i=1}^t v_i d_i$.
The suffix sums $v_i=\sum_{j=i}^t a_j$ give
\[
 W(v)=\sum_{i<t}\Delta_i u_i+v_tu_t=W,\qquad v_1=B .
\]
Call the path ordinary through $h$ if $\Delta_2=0$ and $|\Delta_i|\le1$
for $1\le i<h$. The endpoint $v_h$ is unrestricted.

Set $g(j)=p(j)+1$ for $j\ge2$ and $c(i)=\max\{j:g(j)\le i\}$.
By \eqref{eq:tri-range}, $c(T_s)=T_{s+1}$ for $s\ge1$, and $c$ increases
by two just after each triangular index and by one elsewhere.
Since $d_j=\sum_{g(j)\le i<j}d_i$, eliminating $d_t,\ldots,d_2$ in
that order gives integer coefficients
\begin{equation}\label{eq:descent-rho}
 \rho_i=v_i+\sum_{i<j\le\min(t,c(i))}\rho_j,\qquad
 \rho_1=W(v),\qquad
 \rho_i=2\rho_{i+1}+\Delta_i\quad(g(t)\le i<t).
\end{equation}
In particular $v_t>0$ and $\Delta_i\ge-1$ on the last window force
$\rho_i>0$ throughout it.

We use three elementary bounds for $i\ge8$,
\begin{equation}\label{eq:descent-growth}
 9u_i\le5u_{i+1},\qquad U(i)<5u_i/4,\qquad U(i)+50<u_{i+1}.
\end{equation}
Indeed $u_{j+2}\ge u_{j+1}+u_j$ follows by induction since
$p(j+2)\le j-1$ for $j\ge1$ and $d_{j+2}=u_{j+1}-u_{p(j+2)}$. Thus $u_i\ge5u_{i-4}\ge5u_{p(i+1)}$.
The second bound follows by induction from $U(8)=95$. The third follows
for $i\ge9$ since $u_9=161$, and holds directly for $i=8$.

\Needspace{6\baselineskip}
\begin{lemma}\label{lem:anchor}
Suppose $(W(v),v_1)\in\mathcal A$.
\begin{enumerate}[label=(\alph*),nosep]
\item An ordinary path of length $t\ge8$ is impossible.
\item For $t\ge19$, if the path is ordinary through $13$, the coefficients
$\rho_{14},\ldots,\rho_t$ cannot all be positive.
\item For $t\ge19$, suppose the path is ordinary through
$h\ge\max(13,g(g(t))-1)$ and $\Delta_i\le1$ for $i\le g(t)-2$.
Then some $\rho_i\le0$ on $[g(t),t]$. The same holds if we allow
$\Delta_q\le2$ at one triangular $q\ge h$ with $g(t)\le c(q)+1$ and $c(q)+2\le t$.
\end{enumerate}
\end{lemma}

\begin{proof}
Part (b) uses just the first twelve steps of \eqref{eq:descent-rho}.
Appendix~\ref{app:descent} gives the integer elimination and checks (a)
for $8\le t<19$.

Suppose the last window in (c) is positive. By (b), choose the last
$\rho_{s-1}\le0$ with $15\le s\le g(t)$. Stop elimination just before
$s-1$. The remaining path is
\[
 z_i=v_i+\sum_{s\le j\le\min(t,c(i))}\rho_j\quad(i<s),\qquad
 z_{s-1}=\rho_{s-1}\le0,\qquad W(z)=W(v).
\]
It agrees with $v$ through $a=g(s)-1$, where $8\le a\le h$.
For $a\le i\le s-2$, $c(i+1)\ge s$ and $c(i+1)<t$ since $i+1<g(t)$.
Each step therefore adds at least one positive integer to the correction.
At the exceptional $q$ it adds both $\rho_{c(q)+1}$ and $\rho_{c(q)+2}$,
since $c(q)\ge s-1$ there. Thus $z_a\le\cdots\le z_{s-1}\le0$.

If $z_a=0$ this whole segment vanishes. If $z_a<0$ and a later term
is negative, then $d_j\ge d_{a+1}$ for $j>a$, since $g(j+1)\le j-1$ for $j\ge2$. Hence
\[
 W(z)\le U(a)-u_a-d_{a+1}=U(a)-u_{a+1}<-50 .
\]
Thus cutting at $a$ preserves both $W$ and $v_1$ and leaves an ordinary
path. This proves (a) by strong induction, since a zero endpoint reduces the length and a nonzero
endpoint can be made positive by reflection, forcing positivity on the last
window. Now (a) rules out the cut in (c) as well.
\end{proof}

Write $R(q,w,b)$ if digits $e_i\in\{0,1,2\}$ on $I_q$ have
$\sum e_i u_i=w$ and $\sum e_i=b$.
\Needspace{6\baselineskip}
\begin{lemma}\label{lem:band}
No row in $\{-1,0,1\}^{I_q}$ has weight $\pm50$ and coefficient sum in
$\{0,\pm2,\pm4\}$. In particular, for $H\ge8$ and every $q$,
\[
 \neg R(q,P(H)-50,H-4).
\]
\end{lemma}
\begin{proof}
Take suffix sums after padding the signed row with zeros and apply
Lemma~\ref{lem:anchor}(a). For the displayed claim, \eqref{eq:descent-growth}
forces every digit above $H$ to vanish and $e_H\le1$. Pad missing
digits by zero. Subtract one on $I_H$ and retain $e_H$. The signed
weight is $-50$ and the sum is $-2$.

More explicitly, for $3\le i\le j-2$ and $\sigma=\pm1$, a representation
on $I_i$ of weight $E(j)-u_{i+1}-50\sigma$ cannot have any of the five
counts $j-4+\delta$ with $\delta=0,\pm2,\pm4$. Pad to $I_j$ with zeros,
put one at $i+1$, subtract one on $I_j$, and append a signed $+1$ at $j$.
This gives weight $-50\sigma$ and sum $\delta$. Parity matters here,
as $u_4-u_5-u_7=-50$ has coefficient sum $-1$.
\end{proof}

\subsection{Descent by one triangular block}
For $h\le t$ call $v$ a staircase at $h$ if it is ordinary through $h$,
all steps satisfy $\Delta_i\le1$, the step at $h$ is at least $-3$ when
present, and all later steps are at least $-2$. Impose also the implication
\begin{equation}\label{eq:linked}
 h<j<t,\quad\Delta_j=-2\quad\Longrightarrow\quad
 \Delta_h<0,\quad \Delta_i\le0\quad(h\le i<j).
\end{equation}
This directional condition survives a cut. The separate step bounds would admit a spurious solution. For example the path
\[
 (-2,-3,-3,-4,-3,-2,-3,-2,-1,-2,-3,-2,-1,-2,-2,0,-1,1,0,0,0)
\]
at $h=15$ has target $(-26,-2)$ and endpoint zero. It violates \eqref{eq:linked} since $\Delta_{17}=-2$ but $\Delta_{16}=1$ (\lean{prior\_needed}).

\Needspace{6\baselineskip}
\begin{lemma}\label{lem:stair}
If $r\ge6$, $K\le t$ and $g(t)\le K+1$, no staircase at $K$
has $(W(v),v_1)\in\mathcal R$.
\end{lemma}
\begin{proof}
Remove trailing zeros down to length $K$ if necessary. Length $K$ is
ordinary. A negative endpoint is impossible since reflection makes the
last window positive and Lemma~\ref{lem:anchor}(c) applies with $h=K$.
For a positive endpoint, take the last $\rho_b\le0$ on $[g(t),t]$,
which exists by the same lemma. Equation~\eqref{eq:descent-rho} gives
$\Delta_b\le-2$, hence $b\ge K$. Since $\Delta_b\ge-3$, we have
$\rho_{b+1}=1$. Whenever $b<i<t$ and $\rho_i=1$, the lower bound
$\Delta_i\ge-2$ forces $\rho_{i+1}=1$ as well. Elimination down to $b$ gives
\[
 z_i=v_i+\max(0,\min(t,c(i))-b)\quad(i\le b),\qquad
 z_b=2+\Delta_b\le0 .
\]
Both target coordinates are unchanged, and no step increases.

If $b>K$, then $z_b=0$. By \eqref{eq:linked},
$z_K<0$ and $z_i\le0$ on $[K,b]$. Trim to the last negative term,
at $t'\ge K$, and reflect. The reflected path is ordinary through
$h=\min(K,g(b+1)-1)\ge13$, with $g(t')\le h+1$. Its last window is
positive, contradicting Lemma~\ref{lem:anchor}(c).

Thus $b=K$. The added term vanishes through $H$, increases first by
$\min(2,t-K)$, then by ones until constant, since $c(H)=K$ and
$c(H+1)=K+2$. The new path is a staircase at $H$. Indeed a step
$-2$ after $H$ requires an increment there, so all previous increments
back to $H$ were positive and the first was two. This proves
\eqref{eq:linked}. The new endpoint $z_K$ is nonpositive and $g(K)=H$.
Repeat until the staircase is at $15$ and has length $21$. Reflection
again excludes a negative endpoint. Appendix~\ref{app:descent}
checks the six remaining steps when the endpoint is zero.
\end{proof}

\begin{proof}[Proof of Theorem~\ref{thm:no-early}]
Appendix~\ref{app:descent} treats $m=1,2$, including the exceptional
$N_1=20$. Take $r\ge6$. Each row of \eqref{eq:virtual} gives a staircase
at $K$ with $|\Delta_i|\le1$ for $K<i<n$. At $n=K$ the two added
coefficients combine in the unrestricted endpoint. Since
$g(L+2)=K+1$, Lemma~\ref{lem:stair} excludes every $K\le n\le L+2$.

It remains to treat $n=L+3$, with $g(n)=K+2$. A zero endpoint reduces
to the preceding case. A positive endpoint would give a positive last
window, contrary to Lemma~\ref{lem:anchor}(c). For $x$ or $y$ a negative
endpoint is equally impossible after reflection, since the exceptional
step at $K$ is then at most two and $c(K)=L$.

For $-G$ a negative endpoint means $b>0$. Since $M=b u_n+G\le P(n)$,
\eqref{eq:descent-growth} forces $b=1$. Hence $e_i=1-f_i$ yields
$R(n,E(n)-G,L)$. Set
\[
 X=49+\sum_{j=0}^{r-2}u_{T_j},\qquad V=E(L)+50 .
\]
For clarity, $E(3)=-3$ and $E(i+1)-E(i)=u_{p(i+1)}$ for $i\ge3$.
Up to $T_s$, the indices $p(4),\ldots,p(T_s)$ run from $1$ to
$T_{s-1}-1$ in order, repeating exactly $T_1,\ldots,T_{s-2}$ once
each by \eqref{eq:tri-range}. Consequently
$E(T_s)=P(T_{s-1})-1+\sum_{j=1}^{s-2}u_{T_j}$ for $s\ge3$.
Also $p(L+1)=p(L+2)=K$ and $p(L+3)=K+1$. These give
\[
 E(K)=P(H)+X-50,\qquad V=P(K)+u_H+X,\qquad E(n)-G=V+u_{K+1}.
\]
Here $V<u_K+5u_H$ by $X\le U(H)+49$ and \eqref{eq:descent-growth}.
Since $u_K\ge13u_H$ by six Fibonacci steps and
$u_{K+i}=2u_{K+i-1}-u_H$ for $i=1,2$, we get
\[
 2P(K)<V+u_{K+1}<u_{K+2}<2u_{K+1}.
\]
Thus all digits above $K+1$ vanish. If $e_{K+1}=1$, the remaining digits
padded to $I_L$ give $R(L,V,L-1)$. Subtract one on $I_L$ and append
$+1$ at $L$. This gives signed weight $50$ and sum $2$, contradicting
Lemma~\ref{lem:band}.

If $e_{K+1}=0$, then $e_K=1$ or $2$. In the first case complement the
remaining digits on $I_K$ by $e_i\mapsto2-e_i$. Their weight and sum are
\[
 2P(K)-(V+u_{K+1}-u_K)=P(H)-50,\qquad 2(K-2)-(L-1)=H-4,
\]
excluded by Lemma~\ref{lem:band}. In the second case the remaining weight
is $V-u_H$ and the sum is $L-2$. Pad to $I_L$, subtract one there,
and add $+1$ at both $H$ and $L$. The result again has weight $50$
and sum $2$. Its suffix path ends at $+1$ with a possible step of two
at $H$, so its last window is positive. Apply Lemma~\ref{lem:anchor}(c) with $t=L$, $h=q=H$ and
$c(H)=g(L)=K$. This excludes the last case.
\end{proof}

\begin{proof}[Proof of Theorem~\ref{thm:windows}]
The bracket for $\delta_m$ in Section~\ref{sec:entry} proves positivity and exact overlap. Theorem~\ref{thm:no-early} supplies distinctness up to $N_m-1$. Equation~\eqref{eq:witness} and its propagation give all failures from $N_m$ on. Intersecting the first interval with the height test gives the second.
\end{proof}

\subsection{Why each repeated sum has two representations}\label{sec:onlygap}

\begin{proposition}\label{prop:singles}
For every $m\ge1$ and $n\ge K_m$, neither $x$ nor $y$ belongs to $D(C)$. Every collision exchanges $x$ and $y$. Each subset sum has at most two representations.
\end{proposition}
\begin{proof}
Write $K=K_m$, $L=K_{m+1}$. A single-entry test in \eqref{eq:virtual} gives a path with target $(-24,0)$ or $(-26,-2)$, ordinary steps except for $\Delta_K\in[-2,0]$ when $K<n$, and the pin $v_2=v_3$. For $K<n$, adding one to $\Delta_K$ and leaving the other steps unchanged recovers $f$ for the $x$ test and $-f$ for the $y$ test. The terminal coefficient is determined by the prescribed sum. Thus for $K<n<N_m$ such a path would contradict Theorem~\ref{thm:no-early}. For prefixes with endpoint between $8$ and $K$ we use Lemma~\ref{lem:anchor} on the ordinary path.

Suppose a path survives with minimal endpoint $n\ge N_m$. A zero last value permits immediate truncation. Otherwise reflect the whole path if necessary to make the last value positive, keeping track of the target sign. Now the upper step bound is one except for a possible two at $K$. We have $g(n)>K$ and $n\ge L+2$. In the backward elimination the coefficients from $g(n)$ through $n$ are positive by the ordinary lower step bound there. If all coefficients from 14 on are positive, use the initial inequalities of Lemma~\ref{lem:anchor}(b). At $K=10$ the first seven steps are still ordinary. Before reflection $\Delta_{10}\le0$ suffices since only the upper bound on that step is used. After reflection $\Delta_{10}\le2$ replaces $j+1\le2k$ by $j\le2k$ in Appendix~\ref{app:descent}. For each of $(24,0),(26,2)$ the same elimination leaves no integer $b$ in any of the $3^6$ cases.

Otherwise let $t-1\ge14$ be the last nonpositive coefficient. Set $a=g(t)-1\ge8$ and eliminate the suffix $[t,n]$. The residual $z$ agrees with the path through $a$, has $z_{t-1}\le0$ and vanishes from $t$ on. On $[a,t-1]$ it is nondecreasing except possibly across $K$. Indeed each step of the eliminating vector drops by at least one. If the residual drops at $K$, then $t\ge L+2$, since for $t<L+2$ both indices $L+1,L+2$ belong to the positive suffix and $c(K)=L$, $c(K+1)=L+2$. A drop requires $a\le K$, hence $t\le c(K+1)=L+2$. Thus $t=L+2$, $a=K$ and the positive drop $\Delta_K-\rho_{L+2}$ is exactly one. The prefix through $K+1$ is now ordinary.

For clarity, on a nondecreasing front starting at $j=a$ (or $j=K+1$ in the last case) every value is nonpositive. If the first is zero the front vanishes. If it is negative, a further negative value would give
\[
 \sum_{i=1}^n z_i d_i
 \le U(j)+\mathbf 1_{\{K<j\}}u_K-u_{j+1}<-50 .
\]
Here summation by parts bounds the prefix using its upper step bounds, and the additional negative value costs at least $d_{j+1}$. With no extra step use \eqref{eq:descent-growth}. For $j>K$ use $U(j)+u_{j-1}+50<u_{j+1}$ for $j\ge11$. This holds at 11 and the margin increases by $u_{j-1}-u_{p(j+1)}-u_{p(j+2)}>0$ at each step, since $p(j+2)\le j-3$ and $u_{j-1}\ge(3/2)^2u_{j-3}$. Thus the dot product survives on the shorter prefix. An ordinary prefix contradicts Lemma~\ref{lem:anchor}. Otherwise undo the reflection and apply minimality at the same $K$. This is the endpoint induction in \lean{side\_impossible}.

Finally, $x+y\notin D(C)$ by the fixed total. Of the four translates in \eqref{eq:four}, only those by $x$ and $y$ can meet. Each translate is itself repetition-free.
\end{proof}

\Needspace{16\baselineskip}
\section{Counting the first collisions}\label{sec:first-counts}

Fix $n=N_m$. A collision is an unordered pair of distinct subsets of
$J_{m,n}$ with equal sum. Write the pair as $(A,B)$ with $y\in A$.
Proposition~\ref{prop:singles} puts $x$ in $B$ and neither new element in the
intersection. We count these pairs by
\[
 k=|A\cap B|,\qquad a=|A\setminus B|,\qquad b=|B\setminus A|.
\]
Throughout this section a binomial coefficient is zero when its lower
index is negative or exceeds its upper index.

\Needspace{6\baselineskip}
\begin{theorem}[First collisions by intersection size]\label{thm:first-counts}
For $m\ge2$ put $t=m-2$ and
\[
 F_c(t)=\binom{2t+c}{t}-\binom{2t+c}{t-2},
 \qquad U=F_1(t),\qquad V=F_2(t).
\]
For each $k\ge0$ the following table gives all classes and their counts.
\[
\begin{array}{ccc}
\toprule
  \text{Parameter} & (a,b) & \text{Number of pairs}\\
\midrule
  m=1 & (10,9) & \binom{1}{k}\\[2pt]
  m\ge2 & (2m+8,2m+7) & (U+V)\binom{T_m-1}{k}\\[2pt]
  m\ge2 & (2m+9,2m+8) & V\binom{T_m-3}{k}\\
\bottomrule
\end{array}
\]
In particular the number $D_m$ of sums with two representations satisfies
\[
 D_1=2,\qquad D_m=2^{T_m-3}(4U+5V)\quad(m\ge2).
\]
There are $2^{N_m}-D_m$ distinct subset sums.
\end{theorem}

For example, at $m=2$ and $n=25$ the three disjoint pairs have sums
$91\,382\,789$, $99\,693\,846$ and $91\,384\,989$. The retained indices unused by either subset in each pair
are $\{3,8\}$, $\varnothing$ and $\{3,14\}$, respectively. Choosing common
elements gives $4+1+4=9$ repeated values.

\subsection*{From subsets to words}
Let $I_q=\{0,\ldots,q-1\}\setminus\{0,2\}$. At $i\in I_n$ let $f_i$
be the indicator of $u_n-u_i$ in $A$ minus its indicator in $B$.
Set $f_0=f_2=0$. The signed word $f$ satisfies
\begin{equation}\label{eq:word-target}
 \sum_{i\in I_n} f_i u_i=\beta u_n+G,\qquad
 \beta=\sum_{i\in I_n}f_i=a-b,\qquad f_i\in\{-1,0,1\}.
\end{equation}
Conversely, the signs determine the two differences of the subsets once
$y$ and $x$ have been put on their respective sides. Each zero on $I_n$
allows the corresponding element to be put in both subsets or in neither.
Thus a word with $Z$ such zeros gives exactly $\binom Zk$ pairs with
intersection size $k$. The word and the common subset can both be read
back from the pair, so there is no factor of two.

\subsection*{Recursion on triangular blocks}
For a variable $r\ge4$ write $H=T_{r-1}$ and $K=T_r$. For $H\le z<K$
let $\mathcal W_r(z)$ consist of digit words on $I_K$ with
\[
 e_i\in\{0,1,2\},\qquad
 \sum e_i u_i=P(z)+u_K-50,\qquad \sum e_i=z-3.
\]
We write zeros at the two omitted positions when displaying a word.
All index intervals below are half-open unless indicated otherwise.

\Needspace{6\baselineskip}
\begin{lemma}\label{lem:word-recursion}
Every solution of \eqref{eq:word-target} has $\beta=1$. For $m\ge2$,
take $r=m+3$. Its suffix is $f_K=f_{K+1}=-1$ and $f_i=1$ for
$K+2\le i<n$. The prefixes $e_i=1+f_i$ on $I_K$ run bijectively
through $\mathcal W_r(H+1)$.

For $r\ge5$ the set $\mathcal W_r(H)$ is empty. If $H<z<K$, every
word in $\mathcal W_r(z)$ is obtained uniquely by taking $z\le p<K$,
a word in $\mathcal W_{r-1}(p-r)$ and appending the following block
in increasing index order.
\[
\begin{array}{c|ccccc}
 i & H & H<i<z & z\le i<p & p & p<i<K\\ \hline
 e_i & 0 & 1 & 0 & 2 & 1
\end{array}
\]
At $r=4$ the complete list of pairs $(z,e)$ is
\[
 \mathsf A=(8,\mathtt{0001020002}),\quad
 \mathsf B=(9,\mathtt{0000020202}),\quad
 \mathsf C=(9,\mathtt{0001020012}).
\]
\end{lemma}

\begin{proof}
The elimination argument in Appendix~\ref{sec:triangular-suffix}
proves the assertion about $\beta$, the initial reduction and the
necessity of the displayed block. To check the reverse step, note that
$E(K)-E(p)=P(H)-P(p-r)$ by summing
$E(i+1)-E(i)=u_{i-r}$ for $p\le i<K$.
The block adds $z+r-p$ to the digit sum and adds
\[
 P(z)-P(H+1)+2u_p+P(K)-P(p+1)
   =P(z)+u_K-P(p-r)-u_H
\]
to the weight. This gives both equations in the definition of
$\mathcal W_r(z)$. The last digit $2$ in the block determines $p$.
For the roots, read positions from right to left, subtracting
$(e_i u_i,e_i)$ from the two targets for each possible digit and
keeping precisely the branches ending at $(0,0)$. This gives the three
words above for $z=6,7,8,9$ taken together.
\end{proof}

\begin{proof}[Proof of Theorem~\ref{thm:first-counts}]
For $m=1$ the digits $1-f_i$ on $I_{20}$ have targets $(4458,17)$.
The same subtraction gives the unique word
$\mathtt{02012022202220000000}$. Its one retained digit $1$ gives one
free position.

For $m\ge2$ fix a root and read the recursion from that root towards
the prescribed final word. At level $r$ put $i_r=T_r-z$.
The preceding level has $i_{r-1}=T_r-p$. Thus $i_4=h$ is $2$ for
$\mathsf A$ and $1$ for $\mathsf B,\mathsf C$, and $i_{m+3}=m+2$.
There are $t=m-2$ intermediate choices. They are exactly the weakly
increasing sequences starting at or above $h$ with $i_{4+j}\le j+3$
for $1\le j\le t$. Indeed these bounds give $H<z\le p<K$ at every
step, and $i_{r-1}$ recovers the pivot $p$.

Put $c=3-h$. Draw a path from $(0,0)$ to $(t,t+c)$ with unit east and
north steps, placing its $j$th east step at height $i_{4+j}-h$.
Reading the heights recovers the sequence. The bounds say that the
path stays at or below $y=x+c+1$. Reflect the part of a violating path
after its first visit to $y=x+c+2$ in that line. The new endpoint is
$(t-2,t+c+2)$ and every path to this endpoint meets the line.
Reflection is its own inverse. Hence the root contributes $F_c(t)$
words, including the cases $t<2$ when no path violates the bound.

To count free positions, let $\epsilon=2$ for $\mathsf B$ and $0$
for the other roots. At level $r$ the number $Z_r$ of retained digits
equal to $1$ satisfies
\[
 Z_r+\epsilon+2=T_{r-3}+z-H.
\]
This holds for the three roots, whose counts are $1,0,2$ in order.
The appended block contributes $(z-H-1)+(K-p-1)$, exactly the
increment on the right when the preceding parameter is $p-r$.
The final suffix adds no free positions. Thus $U+V$ words have
$Z=T_m-1$, and $V$ have $Z=T_m-3$.

Now $a+b=n-Z$ and $a-b=1$. Substitution of $N_1=20$ or
$N_m=T_m+4m+14$ for $m\ge2$ gives the displayed classes.
Summing $\binom Zk$ over $k$ gives $2^Z$ choices per word.
Since no sum has three representations, each pair accounts for one
repeated value and reduces the number of distinct sums by one.
\end{proof}

\Needspace{12\baselineskip}
\section{Rigidity for the fixed upper tail}\label{sec:tail}

Keeping the largest $n-2$ elements gives a different conclusion. Write
$C_{n-2}=S_n\setminus\{a_0(n),a_1(n)\}$. This core differs from $C$ in \eqref{eq:family}. We retain the statements from the earlier version \cite{ShenV1} and include the proofs to make the comparison precise.

\Needspace{6\baselineskip}
\begin{theorem}[Universal $\{2d, 3d\} \mapsto \{d, 2d\}$ swap lemma]\label{thm:swap}
Let $C$ be any finite list of natural numbers and let $d \in \N$. If $(3d) :: (2d) :: C$ has distinct subset sums, then $(2d) :: d :: C$ also has distinct subset sums.
\end{theorem}

\begin{proposition}[Double forbidden bands, after Lunnon {\cite[Theorem~3.9]{Lunnon1988}}]\label{prop:bands}
For every $n \ge 5$,
\[
  \bigl[1,\, a_1(n) - a_0(n) - 1\bigr] \subseteq D(C_{n-2})
  \qquad\text{and}\qquad
  \bigl[a_1(n) + 1,\, a_0(n) + a_1(n) - 1\bigr] \subseteq D(C_{n-2}).
\]
\end{proposition}

\Needspace{6\baselineskip}
\begin{theorem}[All-$n$ tail extension dichotomy]\label{thm:dichotomy}
Let $n \ge 5$ and let $x, y \in \N \setminus C_{n-2}$ satisfy $0 < x < y < a_0(n) + a_1(n)$. If the $n$-element set $C_{n-2} \cup \{x, y\}$ is sum-distinct, then one of the following holds.
\begin{enumerate}[label=\textup{(\roman*)}]
  \item $(x, y) = (a_0(n), a_1(n))$, or
  \item $p(n) = p(n-1)$ and $(x, y) = (a_1(n) - a_0(n), a_0(n))$.
\end{enumerate}
The guide repeats precisely at $n=\tau(s)=\binom{s-1}{2}+2$ for $s\ge4$, giving $5,8,12,17,23,\ldots$. At every such transition the second pair gives a sum-distinct set with the same maximum $u_n$.
\end{theorem}

Lunnon \cite[Section~5, p.~309]{Lunnon1988} observed the triple $\{2d,3d,4d\}$ at $n=3,5,8$, described the replacement of $3d$ by $d$ and asked about its recurrence at transitions. The examples at $5$ and $8$ also appear in tables \cite{OEIS-A096858,OEIS-A276661}. Theorem~\ref{thm:dichotomy} proves the general transition statement for $n\ge5$ and rules out any further extensions under the strict bound.

\subsection{Signed interval coverage}
To formalize Proposition~\ref{prop:bands} uniformly for all $n \ge 5$ inside Lean~4, we give a self-contained inductive proof of the Lunnon-type signed subset-sum interval bounds \cite[Theorem~3.9]{Lunnon1988} graded by coefficient sum (bias).

\begin{definition}[Bias-$k$ signed subset sums]
For integers $m \ge 0$ and $k \in \Z$, let
\[
  \mathcal{S}_k(m) := \left\{ \sum_{j=0}^{m} \varepsilon_j u_j : \varepsilon_j \in \{-1, 0, 1\},\ \sum_{j=0}^{m} \varepsilon_j = k \right\} \subseteq \Z.
\]
Clearly $\mathcal{S}_{-k}(m) = -\mathcal{S}_k(m)$, $0 \in \mathcal{S}_0(m)$, and for every $m \ge 0$,
\begin{equation}\label{eq:Sk-step}
  \mathcal{S}_k(m+1) = \mathcal{S}_k(m) \;\cup\; \bigl(u_{m+1} + \mathcal{S}_{k-1}(m)\bigr) \;\cup\; \bigl(-u_{m+1} + \mathcal{S}_{k+1}(m)\bigr).
\end{equation}
\end{definition}

For $m \ge 0$ and $0 \le k \le m + 1$, define integer endpoints $L(m, k)$ and $R(m, k)$ by
\begin{align*}
  L(m, k) &:= 1 + \sum_{j=1}^{k+1} u_{m+j} - u_{m+k+2}, \\
  R(m, 0) &:= u_{m+2} - u_{m+1} - 1, \\
  R(m, k) &:= u_{m+2-k} - 1 + \sum_{j=m+2-k}^{m} u_j \qquad (1 \le k \le m+1).
\end{align*}
Note that $L(m, 0) = -R(m, 0)$, $R(m, 1) = u_{m+1} - 1$, and whenever $L(m, k) > R(m, k)$ the integer interval $[L(m,k), R(m,k)]$ is empty. Immediate telescoping from the definitions and \eqref{eq:cg-rec} yields four exact identities.
\begin{align}
  L(m+1, k) &= -u_{m+1} + L(m, k+1), \label{eq:L-sub}\\
  R(m+1, k+1) &= u_{m+1} + R(m, k) \qquad (0 \le k \le m+1), \label{eq:R-add}\\
  L(m, k) - L(m+1, k) &= u_{m+1} - u_{p(m+k+3)}, \label{eq:idA}\\
  \bigl(u_{m+1} + L(m, k)\bigr) - L(m, k+1) &= u_{m+1} - u_{p(m+k+3)}. \label{eq:idB}
\end{align}
Summing \eqref{eq:idB} from $k = 0$ and using $u_{m+1} + L(m, 0) = 1 + 2u_{m+1} - u_{m+2} = 1 + u_{p(m+2)}$ gives the telescoping representation (\lean{ConwayGuy.u\_add\_L\_eq\_sumP}).
\begin{equation}\label{eq:sumP}
  u_{m+1} + L(m, k) = 1 + \sum_{j=0}^{k} u_{p(m+2+j)}.
\end{equation}

We use the following property of the triangular index $r(n)$.

\Needspace{6\baselineskip}
\begin{lemma}[Triangular shift lemma]\label{lem:shift}
For all integers $m \ge 1$ and $k \ge 1$, if $p(m + k + 1) < m$, then $r(m + 1) \ge k + 1$, $k \le m$, and
\[
  p(m + 1 + i) \le m - k + i \qquad \text{for every } i \ge 0.
\]
\end{lemma}

\begin{proof}
Since $p(t) = t - r(t)$, the hypothesis $p(m+k+1) \le m - 1$ is equivalent to $r(m+k+1) \ge k + 2$, which by \eqref{eq:tri-range} means $m + k + 1 \ge \tau(k+2)$. Because $\tau(k+2) = \tau(k+1) + k$, subtracting $k$ gives $m + 1 \ge \tau(k+1)$, i.e., $r(m+1) \ge k + 1$. Since $r(t) \le t$ for $t \ge 2$, this implies $k + 1 \le m + 1$, so $k \le m$. Finally, by monotonicity of $r$, for every $i \ge 0$ we have $r(m+1+i) \ge r(m+1) \ge k+1$, whence $p(m+1+i) = (m+1+i) - r(m+1+i) \le m - k + i$.
\end{proof}

\Needspace{6\baselineskip}
\begin{lemma}[Overlap bound]\label{lem:overlap}
For all $m \ge 0$ and $k \ge 1$, if $p(m + k + 2) < m + 1$, then $k \le m + 1$ and
\[
  u_{m+1} + L(m, k-1) \le R(m, k) + 1.
\]
\end{lemma}

\begin{proof}
Applying Lemma~\ref{lem:shift} with $m$ replaced by $m+1$ gives $k \le m+1$ and $p(m+2+i) \le m + 1 - k + i$ for all $i \ge 0$. By \eqref{eq:sumP}, the desired inequality reads
\[
  1 + \sum_{i=0}^{k-1} u_{p(m+2+i)} \le u_{m+2-k} + \sum_{i=1}^{k-1} u_{m+1-k+i}.
\]
Because $u$ is strictly increasing (\lean{ConwayGuy.cgU\_strictMono}), at $i = 0$ we have $p(m+2) \le m + 1 - k < m + 2 - k$ and therefore $1 + u_{p(m+2)} \le u_{m+2-k}$. For each $1 \le i \le k - 1$, $p(m+2+i) \le m + 1 - k + i$ yields $u_{p(m+2+i)} \le u_{m+1-k+i}$. Summing termwise completes the proof.
\end{proof}

\Needspace{6\baselineskip}
\begin{theorem}[Bias-$k$ interval coverage, after Lunnon {\cite[Theorem~3.9]{Lunnon1988}}]\label{thm:coverage}
For every $m \ge 0$ and every $0 \le k \le m + 1$,
\[
  \bigl[L(m, k),\, R(m, k)\bigr] \cap \Z \subseteq \mathcal{S}_k(m).
\]
\end{theorem}

\begin{proof}
We proceed by induction on $m$. For $m = 0$, $u_0 = 0, u_1 = 1, u_2 = 2, u_3 = 4$ give $L(0,0) = R(0,0) = 0 \in \mathcal{S}_0(0)$ and $L(0,1) = R(0,1) = 0 \in \mathcal{S}_1(0)$ (taking $\varepsilon_0 = 1$).

Assume the claim holds at $m$, and let $0 \le k \le m + 2$ and $z \in [L(m+1,k), R(m+1,k)]$.

\smallskip
\noindent\emph{Case 1, $k = 0$.}
If $z = 0$, then $z \in \mathcal{S}_0(m+1)$. If $z \le -1$, then by \eqref{eq:L-sub} and $R(m,1) = u_{m+1} - 1$,
\[
  L(m, 1) = u_{m+1} + L(m+1, 0) \le z + u_{m+1} \le u_{m+1} - 1 = R(m, 1),
\]
so $z + u_{m+1} \in \mathcal{S}_1(m)$ by the induction hypothesis, hence $z \in -u_{m+1} + \mathcal{S}_1(m) \subseteq \mathcal{S}_0(m+1)$. If $z \ge 1$, then $L(m+1,0) = -R(m+1,0)$ yields $u_{m+1} - z \in [L(m,1), R(m,1)] \subseteq \mathcal{S}_1(m)$, so $z - u_{m+1} \in \mathcal{S}_{-1}(m)$ and $z \in u_{m+1} + \mathcal{S}_{-1}(m) \subseteq \mathcal{S}_0(m+1)$.

\smallskip
\noindent\emph{Case 2, $k = j + 1 \ge 1$.}
By \eqref{eq:R-add}, $R(m+1, j+1) = u_{m+1} + R(m, j)$.
\begin{itemize}[leftmargin=1.5em]
  \item If $z \ge u_{m+1} + L(m, j)$, then $z - u_{m+1} \in [L(m, j), R(m, j)] \subseteq \mathcal{S}_j(m)$, so $z \in u_{m+1} + \mathcal{S}_j(m) \subseteq \mathcal{S}_{j+1}(m+1)$.
  \item Otherwise $z < u_{m+1} + L(m, j)$, so $L(m+1, j+1) < u_{m+1} + L(m, j)$. If $p(m+j+3) \ge m+1$, then monotonicity of $p$ and $u$ gives $u_{p(m+j+4)} \ge u_{p(m+j+3)} \ge u_{m+1}$, so \eqref{eq:idA} and \eqref{eq:idB} imply $u_{m+1} + L(m,j) \le L(m,j+1) \le L(m+1,j+1)$, a contradiction. Hence $p(m+j+3) < m+1$. By Lemma~\ref{lem:overlap} (at $k = j+1$), $j+1 \le m+1$ and $u_{m+1} + L(m, j) \le R(m, j+1) + 1$, so $z \le R(m, j+1)$.
  \begin{itemize}[leftmargin=1.2em]
    \item If $z \ge L(m, j+1)$, then $z \in [L(m,j+1), R(m,j+1)] \subseteq \mathcal{S}_{j+1}(m) \subseteq \mathcal{S}_{j+1}(m+1)$.
    \item If $z < L(m, j+1)$, then $L(m+1, j+1) < L(m, j+1)$, which by \eqref{eq:idA} forces $p(m+j+4) < m+1$. Applying Lemma~\ref{lem:overlap} at $k = j+2$ gives $j+2 \le m+1$ and $u_{m+1} + L(m,j+1) \le R(m,j+2) + 1$, whence $z + u_{m+1} \le R(m, j+2)$. Together with \eqref{eq:L-sub}, $z + u_{m+1} \in [L(m,j+2), R(m,j+2)] \subseteq \mathcal{S}_{j+2}(m)$, so $z \in -u_{m+1} + \mathcal{S}_{j+2}(m) \subseteq \mathcal{S}_{j+1}(m+1)$. \qedhere
  \end{itemize}
\end{itemize}
\end{proof}
\subsection{The two bands and the dichotomy}
\begin{proof}[Proof of Theorem~\ref{thm:swap}]
For a list $C$, take subsets of its positions when forming $\Sigma(C)$. Since $(3d) :: (2d) :: C$ is sum-distinct, $C$ is sum-distinct, and no two sums $u, v \in \Sigma(C)$ can satisfy $u - v = 2d$ (from $(2d)::C$), $u - v = 3d$ (from keeping $2d$ out), or $u - v = d$ (since $u + 2d = v + 3d$). Appending $d$ to $C$ therefore keeps subset sums distinct. Appending $2d$ to $d :: C$ could create a collision only if $(u + \alpha d) - (v + \beta d) = 2d$ for some $u, v \in \Sigma(C)$ and $\alpha, \beta \in \{0, 1\}$, forcing $u - v \in \{d, 2d, 3d\}$---all excluded.
\end{proof}

\Needspace{6\baselineskip}
\begin{lemma}[Signed tail bridge]\label{lem:bridge}
For any $n \ge 3$, $k \in \Z$, and $z \in \mathcal{S}_k(n - 3)$, there exist subset sums $s, t \in \Sigma(C_{n-2})$ such that
\[
  s - t = k\,u_n - z.
\]
\end{lemma}

\begin{proof}
Write $z = \sum_{j=0}^{n-3} \varepsilon_j u_j$ with $\varepsilon_j \in \{-1, 0, 1\}$ and $\sum \varepsilon_j = k$. Let $B_+ = \{j : \varepsilon_j = 1\}$ and $B_- = \{j : \varepsilon_j = -1\}$. Setting $s = \sum_{j \in B_+} (u_n - u_j)$ and $t = \sum_{j \in B_-} (u_n - u_j)$ yields $s, t \in \Sigma(C_{n-2})$ with $s - t = (|B_+| - |B_-|) u_n - \sum_{j=0}^{n-3} \varepsilon_j u_j = k u_n - z$.
\end{proof}

\begin{proof}[Proof of Proposition~\ref{prop:bands}]
Set $m = n - 3 \ge 2$.
\begin{itemize}[leftmargin=1.5em]
  \item \emph{Band 1.} Note that $R(n-3, 0) = u_{n-1} - u_{n-2} - 1 = a_1(n) - a_0(n) - 1$ and $L(n-3, 0) = -R(n-3, 0)$. For any $1 \le d < a_1(n) - a_0(n)$, we have $-d \in [L(n-3, 0), R(n-3, 0)] \subseteq \mathcal{S}_0(n-3)$ by Theorem~\ref{thm:coverage}. Lemma~\ref{lem:bridge} with $k = 0$ yields $s, t \in \Sigma(C_{n-2})$ with $s - t = d$.
  \item \emph{Band 2.} Compute $R(n-3, 1) = u_{n-2} - 1 = u_n - (a_1(n) + 1)$ and
  \[
    L(n-3, 1) = 1 + u_{n-2} + u_{n-1} - u_n = u_n - \bigl(a_0(n) + a_1(n) - 1\bigr).
  \]
  Thus for any $a_1(n) < d < a_0(n) + a_1(n)$, setting $z := u_n - d$ places $z \in [L(n-3, 1), R(n-3, 1)] \subseteq \mathcal{S}_1(n-3)$ by Theorem~\ref{thm:coverage}. Lemma~\ref{lem:bridge} with $k = 1$ yields $s, t \in \Sigma(C_{n-2})$ with $s - t = u_n - z = d$. \qedhere
\end{itemize}
\end{proof}

\Needspace{6\baselineskip}
\begin{lemma}[Step identity]\label{lem:step-id}
For every $n \ge 3$,
\[
  3\bigl(a_1(n) - a_0(n)\bigr) - a_1(n) = u_{p(n)} - u_{p(n-1)} \ge 0,
\]
with equality if and only if $p(n) = p(n-1)$.
\end{lemma}

\begin{proof}
Using $a_1(n) - a_0(n) = u_{n-1} - u_{n-2}$ and \eqref{eq:cg-rec} at $n$ and $n-1$,
\begin{align*}
  3(u_{n-1} - u_{n-2}) - (u_n - u_{n-2})
  &= (2u_{n-1} - u_n) - (2u_{n-2} - u_{n-1}) \\
  &= u_{p(n)} - u_{p(n-1)}.
\end{align*}
Since $p(n-1) \le p(n)$ and $u$ is strictly increasing, the difference is nonnegative and vanishes precisely when $p(n) = p(n-1)$.
\end{proof}

\begin{proof}[Proof of Theorem~\ref{thm:dichotomy}]
Because $x, y \notin C_{n-2}$ and $0 < x < y$, the $n$-element set $C_{n-2} \cup \{x, y\}$ is represented without duplicates by the list $y :: x :: C_{n-2}$. Since its subset sums are distinct, none of $x$, $y$, $y - x$, or $x + y$ can belong to $D(C_{n-2})$. Proposition~\ref{prop:bands} gives three constraints.
\begin{itemize}[leftmargin=1.5em]
  \item $x, y - x \notin [1, a_1(n) - a_0(n) - 1]$ forces $x \ge a_1(n) - a_0(n)$ and $y - x \ge a_1(n) - a_0(n)$.
  \item $y < a_0(n) + a_1(n)$ and $y \notin [a_1(n)+1, a_0(n)+a_1(n)-1]$ force $y \le a_1(n)$.
  \item $x + y \notin [a_1(n) + 1, a_0(n) + a_1(n) - 1]$.
\end{itemize}
Combining $y \le a_1(n)$ with $y - x \ge a_1(n) - a_0(n)$ yields
\[
  x + y = 2y - (y - x) \le 2a_1(n) - \bigl(a_1(n) - a_0(n)\bigr) = a_0(n) + a_1(n).
\]
Since $(a_1(n), a_0(n)+a_1(n))$ is forbidden for $x + y$, there are two cases.
\begin{enumerate}[label=\textup{(\alph*)}]
  \item $x + y = a_0(n) + a_1(n)$. Together with $y \le a_1(n)$ and $y - x \ge a_1(n) - a_0(n)$, this forces $2y \ge 2a_1(n)$, hence $y = a_1(n)$ and $x = a_0(n)$.
  \item $x + y \le a_1(n)$. On the other hand, $x + y = 2x + (y - x) \ge 3(a_1(n) - a_0(n))$. By Lemma~\ref{lem:step-id}, $3(a_1(n) - a_0(n)) \ge a_1(n)$ with equality iff $p(n) = p(n-1)$. Thus $p(n) = p(n-1)$, and equality holds throughout. Hence $x = a_1(n) - a_0(n)$ and $y = 2x = a_0(n)$.
\end{enumerate}
Finally, when $p(n) = p(n-1)$, Lemma~\ref{lem:step-id} gives $a_0(n) = 2d$ and $a_1(n) = 3d$ for $d := a_1(n) - a_0(n)$, so Theorem~\ref{thm:swap} directly guarantees that $y :: x :: C_{n-2}$ with $(x, y) = (d, 2d)$ has distinct subset sums (hence defines an $n$-element sum-distinct set) whenever $S_n = C_{n-2} \cup \{2d, 3d\}$ is sum-distinct.
Bohman's theorem supplies this hypothesis for all $n$.
\end{proof}

Table~\ref{tab:cg-dims} lists the parameters of Theorem~\ref{thm:dichotomy} for $5 \le n \le 17$. Notice that the transition points $n = 5, 8, 12, 17$ are precisely where $u_{p(n)} - u_{p(n-1)} = 0$ and the same-height twin exists.

\begin{table}[ht]
\centering
\caption{Conway--Guy tail extension parameters for $5 \le n \le 17$. Transition points ($p(n)=p(n-1)$) are marked with~$^\ast$.}
\label{tab:cg-dims}
\small
\begin{tabular}{@{}rrrrrrr@{}}
\toprule
$n$ & $u_n$ & $a_0(n)$ & $a_1(n)$ & $a_0+a_1$ & $u_{p(n)}-u_{p(n-1)}$ & Extensions $< a_0+a_1$ \\
\midrule
$5^\ast$  &    13 &     6 &     9 &    15 &   0 & $(6,9)$ and twin $(3,6)$ \\
$6$       &    24 &    11 &    17 &    28 &   1 & unique $(11,17)$ \\
$7$       &    44 &    20 &    31 &    51 &   2 & unique $(20,31)$ \\
$8^\ast$  &    84 &    40 &    60 &   100 &   0 & $(40,60)$ and twin $(20,40)$ \\
$9$       &   161 &    77 &   117 &   194 &   3 & unique $(77,117)$ \\
$10$      &   309 &   148 &   225 &   373 &   6 & unique $(148,225)$ \\
$11$      &   594 &   285 &   433 &   718 &  11 & unique $(285,433)$ \\
$12^\ast$ &  1164 &   570 &   855 &  1425 &   0 & $(570,855)$ and twin $(285,570)$ \\
$13$      &  2284 &  1120 &  1690 &  2810 &  20 & unique $(1120,1690)$ \\
$14$      &  4484 &  2200 &  3320 &  5520 &  40 & unique $(2200,3320)$ \\
$15$      &  8807 &  4323 &  6523 & 10846 &  77 & unique $(4323,6523)$ \\
$16$      & 17305 &  8498 & 12821 & 21319 & 148 & unique $(8498,12821)$ \\
$17^\ast$ & 34301 & 16996 & 25494 & 42490 &   0 & $(16996,25494)$ and twin $(8498,16996)$ \\
\bottomrule
\end{tabular}
\end{table}

\section{Finite classifications across retained cores}\label{sec:finite}

At $n=11$ we have $B_{11}=718$, $p(11)=6\ne5=p(10)$ and
\[
 S_{11}=\{285,433,510,550,570,581,587,590,592,593,594\}.
\]
Theorem~\ref{thm:dichotomy} treats the core obtained by deleting $285,433$. We now allow all $\binom{11}{2}=55$ choices of the deleted pair.

\begin{definition}[Two-replacement neighborhood]
We write \lean{TwoReplacements l} for a list $l$ of natural numbers if there exist $a, b \in S_{11}$ with $a < b$ and $x, y \in \N$ with $0 < x < y$ such that $l$ is a permutation of $y :: x :: ((S_{11}.\mathrm{erase}\,a).\mathrm{erase}\,b)$.
\end{definition}

Note that reinserting one or both deleted elements is permitted, so \lean{TwoReplacements} covers every $11$-element set retaining at least $9$ elements of $S_{11}$, in any order and with unbounded replacement values.

\Needspace{6\baselineskip}
\begin{theorem}[Complete $n = 11$ two-replacement classification]\label{thm:class718}
Let
\[
  P := \{285, 287, 288, 290, 291, 292, 293, 294, 295, 296, 297, 298, 299, 300, 302\},
\]
and for $t \in P$ define $F(t) := \{t, 510, 550, 570, 581, 587, 590, 592, 593, 594, 718\}$. For every list $l$ of natural numbers the following statements hold.
\begin{enumerate}[label=\textup{(\roman*)}]
  \item $l$ satisfies \lean{TwoReplacements l}, $\max(l) \le 718$, and $(\mathrm{sums}\; l).\mathrm{Nodup}$ if and only if $l$ is a permutation of $S_{11}$ or of $F(t)$ for some $t \in P$.
  \item The $15$ lists $F(t)$ ($t \in P$) are pairwise non-permutable and none is a permutation of $S_{11}$.
  \item In particular, no sum-distinct $l$ in \lean{TwoReplacements} satisfies $\max(l) \le 717$ unless $l$ is a permutation of $S_{11}$, and none satisfies $\max(l) \le 593$.
\end{enumerate}
\end{theorem}

The witness $F(285)$ changes the ordering of the subset sums. Sorting elements increasingly as $b_1 < \dots < b_{11}$, we have $b_2 + b_{11} = 510 + 718 = 1228 > 1120 = 550 + 570 = b_3 + b_4$, whereas in $S_{11}$ we have $433 + 594 = 1027 < 1060 = 510 + 550$.

\subsection*{Soundness and completeness of the signed-difference bitmask}
For any list $t$ of natural numbers, define the natural-number bitmask \lean{differences t} recursively by $\mathrm{differences}([]) = 1$ and
\[
  \mathrm{differences}(a :: t) = m \mathbin{|||} (m \ll a) \mathbin{|||} (m \ll 2a), \qquad m = \mathrm{differences}(t),
\]
and set $\mathrm{forbidden}(t) := \mathrm{differences}(t) \gg \sum t$.

\begin{proposition}[\lean{Lower.difference\_sound}, \lean{Class718.maskComplete}]\label{prop:mask}
For any list $t$ of natural numbers and any $i \in \N$, bit $i$ of $\mathrm{differences}(t)$ is set if and only if there exist $u, v \in \Sigma(t)$ with $i + v = (\sum t) + u$. Consequently, bit $d$ of $\mathrm{forbidden}(t)$ is set if and only if $d \in D(t)$ ($u = v + d$ for some $u, v \in \Sigma(t)$).
\end{proposition}

Two consequences give certificates for exclusion and realization.
\begin{enumerate}[label=\textup{(\arabic*)}]
  \item \emph{Necessary four-test criterion} (\lean{Lower.fourTests}). If $x < y$ and $y :: x :: t$ is sum-distinct, then $\mathrm{forbidden}(t)$ has bit $0$ at each of $x$, $y$, $y - x$, and $x + y$.
  \item \emph{Sufficient sequential certificate} (\lean{Class718.works\_sound}). Defining $\mathrm{works}([]) = \mathrm{true}$ and $\mathrm{works}(a::t) = \neg(\mathrm{forbidden}(t).\mathrm{testBit}\,a) \land \mathrm{works}(t)$, we prove $\mathrm{works}(l) = \mathrm{true} \implies (\mathrm{sums}\; l).\mathrm{Nodup}$.
\end{enumerate}

\subsection*{Kernel reflection across the \texorpdfstring{$55$}{55} cores}
For each fixed core $C_{a,b}$ with mask $m = \mathrm{forbidden}(C_{a,b})$ and each candidate $x \in [0, 717]$ with $m.\mathrm{testBit}\,x = \mathrm{false}$, the bitwise union
\[
  \mathrm{covered}(m, a, b, x) := (2^{x+1} - 1) \mathbin{|||} m \mathbin{|||} (m \ll x) \mathbin{|||} (m \gg x) \mathbin{|||} \bigl(\text{if } x = a \text{ then } 2^b \text{ else } 0\bigr)
\]
encodes simultaneously every $y \in [0, 717]$ that is either $\le x$, blocked by one of $y, y-x, x+y \in D(C_{a,b})$, or equal to the original pair $(a, b)$. Checking $\bigl((2^{718} - 1) \mathbin{\&} \mathrm{covered}(m,a,b,x)\bigr) = 2^{718} - 1$ for all $x < 718$ inside Lean's kernel via \lean{decide}---partitioned into $11$ blocks by $a \in S_{11}$---proves \lean{Lower.core717}, from which permutation invariance of subset sums (\lean{Lower.sums\_perm}) yields \lean{Lower.unique717} and \lean{Lower.exclude593}.

At height $y = 718$, the row predicate \lean{Class718.row a b x} checks that for every $a < b$ in $S_{11}$ and every $x < 718$, either one of the four forbidden-bit tests $x, 718, 718 - x, x + 718$ triggers, or $718 :: x :: C_{a,b}$ is a permutation of $F(t)$ for some $t \in P$. Evaluating all $55 \times 718$ rows by \lean{decide} proves exhaustiveness (\lean{Class718.exhaustive}). Evaluating \lean{works (family t)} for all $15$ parameters $t \in P$ proves realization (\lean{Class718.realized}). Combining \lean{Lower.unique717} with \lean{Class718.classification} gives the complete characterization \lean{Class718.complete718}. Finally, summing elements shows $F(s) \sim_{\mathrm{Perm}} F(t) \implies s = t$ (\lean{Class718.distinctClasses}), $718 \notin S_{11}$ gives \lean{Class718.notSeed}, and \lean{Class718.fifteen} confirms $|P| = 15$ with no duplicates.

\begin{remark}[{Why exactly $t \in [285, 302] \setminus \{286, 289, 301\}$?}]
For $C_9$ at $y = 718$ (the isolated hole immediately above Band~2 $[434, 717]$), the four-test criterion $x, 718 - x, 718 + x \notin D(C_9)$ restricts $x \in [1, 717]$ as follows.
\begin{itemize}[leftmargin=1.5em]
  \item $718 - x \notin [434, 717]$ (Band~2) forces $x \ge 285$.
  \item for $303 \le x \le 569$, $x + 718$ falls in the contiguous forbidden block $[1021, 1287] \subseteq D(C_9)$.
  \item for $570 \le x \le 717$ (where $x + 718$ exits $[1021, 1287]$, e.g.\ $583 + 718 = 1301 \notin D(C_9)$), $x$ itself lies in Band~2 $[434, 717] \subseteq D(C_9)$.
\end{itemize}
Together these force $x \in [285, 302]$. Inside $[285, 302]$, the three values $t \in \{286, 289, 301\}$ fail because $718 - 286 = 432$, $718 - 289 = 429$, and $718 + 301 = 1019$ belong to $D(C_9)$, leaving precisely the $15$ parameters in $P$. (The formal classification in Theorem~\ref{thm:class718} checks all four tests directly inside Lean's kernel and does not depend on this remark.)
\end{remark}

\subsection{Three and four deletions}
For all 165 eight-element cores, the two independent tests in \lean{probe3.py}, direct subset-sum bitsets and signed-difference masks, give the following finite check.

\begin{observation}\label{obs:three}
Among non-seed sum-distinct sets of eleven positive integers retaining at least eight elements, none has maximum below $718$. At $718$ there are the fifteen sets of Theorem~\ref{thm:class718} and three with exact overlap eight.
\end{observation}
For the three additional sets the deletions and insertions are
\begin{align*}
  &\text{drop } \{285, 570, 581\} \longrightarrow \text{add } \{148, 296, 718\}, \\
  &\text{drop } \{285, 433, 570\} \longrightarrow \text{add } \{148, 296, 718\}, \\
  &\text{drop } \{285, 570, 581\} \longrightarrow \text{add } \{296, 444, 718\}.
\end{align*}
The three sets retain the top five elements $\{587, 590, 592, 593, 594\}$ and add multiples of $148 = a_1(11) - a_0(11) = a_0(10)$ alongside $718$.

\subsection*{Exact overlap seven}
\Needspace{6\baselineskip}
\begin{theorem}\label{thm:seven}
Let $A$ consist of eleven distinct positive integers and put
\[
 H=\{148,296,581,587,590,592,593,594,718\}.
\]
Then $A$ is sum-distinct with $\max A=718$ and $|A\cap S_{11}|=7$ if and only if it is one of
\[
 H\cup\{510,698\},\qquad H\cup\{550,658\}.
\]
\end{theorem}
\begin{proof}
The first certificate checks all $\binom{11}{7}=330$ choices of retained entries. Adjoining $718$ leaves three slots. A collision inside this base excludes it immediately. Otherwise each single new entry, each sum and absolute difference of two, and each absolute signed sum of three must avoid the base difference set, including zero. Indeed a relation equating any such expression to a difference gives two equal subset sums by moving negative terms to the other side. The exhaustive exclusions in \lean{seven\_retained\_forces\_scale} force $148,296,592$.

Only $592$ of these three is in the seed. Thus six more seed entries can be chosen in $\binom{10}{6}=210$ ways. After adjoining $148,296,718$ to the seven retained entries, just 16 of the ten-element bases $B$ are sum-distinct. The last entry $q$ must be outside the seed and satisfy $0<q<718$. For such a base the two copies of its subset sums, one translated by $q$, are disjoint exactly when $q$ avoids their difference set. The surviving pairs $(B,q)$ are $(H\cup\{510\},698)$ and $(H\cup\{550\},658)$. The reflected counts and masks are checked by \lean{census} and \lean{mask\_table}. Direct checks of both lists and permutation invariance give the converse in \lean{SevenProof.TwoSolutions.seven\_two\_iff}.
\end{proof}

\subsection*{Answer to version 1, Section 5(1)}
Version 1 asked whether the least non-seed height under at most two replacements always equals $a_0(n)+a_1(n)$ at non-transition dimensions $n\ge7$. Henry Chan Jung \cite{Jung} answered this question negatively. Jung's example and exhaustive search give the following local minimum. The Lean proof allows the two inserted entries to have arbitrary total.

\Needspace{6\baselineskip}
\begin{theorem}[Jung]\label{thm:jung}
Among sum-distinct sets $A$ of thirteen positive integers with $A\ne S_{13}$ and $|A\cap S_{13}|\ge11$, the least $\max A$ is $2567$.
\end{theorem}
\begin{proof}
Jung removes $2282,2284$ and inserts $1999,2567$. The $8192$ subset sums are distinct, and $2567<2810=a_0(13)+a_1(13)$. For the lower bound take any eleven retained entries $C$. For $0<x<y\le2566$ the four numbers $x,y,y-x,x+y$ must avoid the differences of subset sums of $C$. Across the 78 choices of $C$, the certified masks leave only reconstructions of the seed (\lean{JungMinimum.unique2566}). This includes a single replacement, since one of the two free entries may restore a seed entry. Together with the example this gives \lean{JungMinimum.minimum2567}. Equal pair totals make the sum test automatic for the example, but the lower bound uses all four tests.
\end{proof}

\section{Formal statements and reproduction}\label{sec:formal}
The supplement \cite{Repo} provides two Lean~4.19.0 replays with fresh project builds. Their import graphs overlap.

\begin{itemize}[leftmargin=1.5em]
\item The \lean{windows} directory contains 140 proof modules, including their local dependencies. The declaration \lean{CGGap.windows} gives Theorem~\ref{thm:windows}, \lean{all\_dimensions} gives coverage with exact overlap and fixed total, and \lean{only\_gap} and \lean{collision\_cases} give Proposition~\ref{prop:singles}. The declarations \lean{first\_statistics}, \lean{class\_profile} and \lean{class\_iff} give the counts and support in Theorem~\ref{thm:first-counts}. An additional file, \lean{LumenSelector.lean}, proves \lean{selectOffset\_valid} and \lean{selectOffset\_opt} for Corollary~\ref{cor:cover}. Its definition uses \lean{Classical.choose} and is noncomputable.
\item The earlier \lean{anc} replay checks 457 project modules against a pinned source inventory. They include the formalization of Bohman's theorem, the fixed-tail and finite results, the entry and persistence proofs and the separate certificates for indices $6,7,8$. The latter three windows are now instances of Theorem~\ref{thm:windows}. The guide equivalence and the passage from row positions to subsets in \lean{RoundedGuide.lean} and \lean{PaperSets.lean} give \lean{BohmanAudit.Paper.triangular\_twin}. The numerical check in Observation~\ref{obs:three} is reported separately.
\end{itemize}

The new replay checks 572 printed axiom reports and three additional reports for the selector. The only axioms allowed are \lean{propext}, \lean{Classical.choice} and \lean{Quot.sound}. As an independent finite check, the script compares all 7,042 signed words exported by Lean for $1\le m\le8$ with a Python generator. It tests the two equalities of \eqref{eq:word-target}, the omitted indices and uniqueness. The universal proofs do not require this comparison.

\subsection*{Version history and acknowledgments}
The fixed-tail dichotomy and the fifteen classes at $n=11$ appeared in the first version \cite{ShenV1}. The V2 author draft added the unconditional seed interface, exact overlap seven, and formalizations of Jung's answer and his entry and persistence laws. This revision replaces the remaining finite list of post-entry checks by the two uniform windows and counts the first collisions. We thank Henry Chan Jung for his construction, his computations for the first five offsets and the minimum at $n=13$, and his entry and persistent-collision arguments, including the initial signed witness \cite{Jung}.

\subsection*{AI assistance disclosure}
OpenAI Codex, ChatGPT and Google Antigravity assisted with searches, proof design, Lean formalization, certificates, attribution checks and editing. The author is responsible for the proofs, their interpretation and the final text.

\appendix

\section{Finite checks for the descent}\label{app:descent}

Here are reproducible integer checks for the boundary cases of
Section~\ref{sec:descent}. All use the recurrence \eqref{eq:cg-rec}.

\subsection{Short signed rows}
Let $F(q,w,b)$ test whether a signed row on $I_q$ has weight $w$ and
coefficient sum $b$. Reject whenever $|w|>P(q)$ or $|b|>q-2$.
For $q=3$ accept exactly when $w=b$. Otherwise use
\[
 F(q,w,b)=\bigvee_{\epsilon=-1}^1
 F(q-1,w-\epsilon u_{q-1},b-\epsilon).
\]
This partitions the rows by the last coefficient. The following tests
all return false.

\begin{enumerate}[label=(\roman*),leftmargin=*]
\item For an ordinary path of length $8\le t<19$, we have
$|v_t|u_t\le50+P(t)<2u_t$ by \eqref{eq:descent-growth}.
Use $v_t$ as the last signed coefficient and pad with zeros.
Test $F(19,W,B)$ for the seven pairs in $\mathcal A$ with $W>0$,
using reflection for $W<0$.
\item For the staircase at $15$ with $v_{21}=0$, let
$\epsilon_{15}\in[-3,1]$ and $\epsilon_{16},\ldots,\epsilon_{20}\in[-2,1]$
range over integers satisfying \eqref{eq:linked} at $h=15$.
For each of the $2430$ choices and $(W,B)\in\mathcal R$ test
$F(15,W-\sum_{i=15}^{20}\epsilon_i u_i,B-\sum_{i=15}^{20}\epsilon_i)$.
\item For $(K,N_m)=(10,20),(15,25)$ take $K\le n<N_m$.
Undo the correction at $K$ in \eqref{eq:virtual}. The three resulting
pairs in the order $x,y,-G$ are
\[
 (w,b)=(u_K-24,1),\quad (u_K-26,-1),\quad (2u_K-50,0).
\]
For every integer $z$ with $|w-zu_n|\le P(n)$ test
$F(n,w-zu_n,b-z)$. These ranges include the possible endpoint $2$.
The numbers of calls before recursion are $(26,26,25)$ for $K=10$
and $(25,25,25)$ for $K=15$.
\end{enumerate}

\subsection{The first twelve steps}
For Lemma~\ref{lem:anchor}(b) write $a,b,\ldots,m$ for
$\rho_1,\ldots,\rho_{13}$. Then $(a,B)\in\mathcal A$ with $B=a-b-c$.
Subtracting adjacent equations in \eqref{eq:descent-rho} and using
$\Delta_2=0$ yields
\[
\begin{aligned}
 c&=a-B-b, & f&=2c-b,\\
 e&=2b-a+\Delta_1-d, & h&=2d-c+\Delta_3-g,\\
 i&=2e-d+\Delta_4, & j&=2f-e+\Delta_5,\\
 l&=2g-f+\Delta_6-k, & m&=2h-g+\Delta_7 .
\end{aligned}
\]
The remaining five steps, using $\rho_{14},\ldots,\rho_{19}\ge1$, imply
\[
 h\le2i,\quad i\le2j,\quad j+1\le2k,\quad k\le2l,\quad l\le2m .
\]
The extra unit in the middle inequality comes from $\rho_{16}+\rho_{17}$.

The following instructions reproduce the elimination using just integer
arithmetic. For each of the $14$ choices of $(a,B)$ and the $3^6$ choices
of steps in the display, substitute into the five inequalities. Eliminate
$k,g,d$ in this order. At each stage divide each nonconstant left side
of $A x\le b_0$ by the gcd of its variable coefficients, dividing
$b_0$ by the same gcd and rounding down. Discard true constant rows
and reject a false one. Keep rows independent of the variable $y$ being
eliminated. For each pair $s y+D\le0$ and $-t y+F\le0$ with $s,t>0$,
retain $tD+sF\le0$. These are necessary conditions. Enumerate the integers
in the resulting interval for $b$, then restore $d,g,k$ in order,
intersecting the integer lower and upper bounds in the saved rows at each
stage. Only $(a,B)=(-26,-2)$ permits any $b$. Counting step choices
separately, the numbers of partial assignments after restoring
$b,d,g,k$ are respectively $20,20,0,0$. This proves the impossibility
claimed in Lemma~\ref{lem:anchor}(b).

\clearpage
\section{The triangular suffix lemma}\label{sec:triangular-suffix}

We prove the remaining assertions of Lemma~\ref{lem:word-recursion}.
We use $P$, $E$, $d_i$, $g$ and the elimination of
Lemma~\ref{lem:anchor}. In particular $E(q)=P(q)-u_q$.

\subsection*{The first bias and the outer block}
By \eqref{eq:word-target}, $|\beta u_n+G|\le P(n)$.
Since $P(n)<5u_n/4$ and $G<2u_{K_m}<3u_n/4$, we have
$|\beta|\le1$. If $\beta=0$, deleting $f_{n-1}$ gives the same gap
equation at $n-1$ with bias $-f_{n-1}$, contradicting minimality.

Suppose $\beta=-1$. For $m=1$ the digits $1+f_i$ on $I_{20}$
would have targets $(5594,17)$, for which the subtraction test in
Section~\ref{sec:first-counts} gives the empty list.
For $m\ge2$ put $r=m+3$, $H=T_{r-1}$, $K=T_r$, $L=T_{r+1}$, so
$n=L+4$. The path
\[
 v_i=-\sum_{j<i}f_j-2\mathbf 1_{\{i\le K\}},\qquad 1\le i\le n,
\]
has $v_1=-2$, $v_n=1$ and $\sum v_i d_i=-50$.
Its steps $\Delta_i=v_i-v_{i+1}$ are $f_i-2\mathbf 1_{\{i=K\}}$.
Here $g(n)=K+3$, $g(g(n))=H+2$. Hence the ordinary prefix through
$K$ and $\Delta_i\le1$ suffice for Lemma~\ref{lem:anchor}(c).
Yet $\rho_n=1$ and $\rho_i=2\rho_{i+1}+\Delta_i$ give strictly
positive corrections throughout $[g(n),n]$, a contradiction.

Thus $\beta=1$. For $m\ge2$ the digits $1-f_i$ have targets
$(Q,n-3)$, with $Q=E(n)-G$. Write $A=u_K$, $h=u_H$.
Summing the increments of $E$ gives
$E(L)-E(K)=h+P(K)-P(H)$ and
$E(n)-E(L)=2A+u_{K+1}+u_{K+2}$. Consequently
\[
 Q=2P(K)+5A-2h-P(H+1)+50,\qquad
 2P(K+1)+u_{K+1}<Q<u_{K+3}<2u_{K+2}.
\]
Indeed $u_{K+1}=2A-h$, $u_{K+2}=4A-3h$,
$u_{K+3}=8A-6h-u_{H+1}$, and \eqref{eq:descent-growth}
gives $A>18h$, $P(K)<5A/4$, $P(H)<5h/4$ and $h\ge309$.
Above $K+2$ all digits vanish. A digit $1$ at $K+2$ would reduce
both targets to those at $n-1$, since $E(n)-E(n-1)=u_{K+2}$.
Padding the remaining digits with zeros up to length $n-1$ would
give an earlier collision. Thus this digit vanishes too. The lower
bound on $Q$ forces a $2$ at $K+1$, and
$Q-2u_{K+1}>2P(K)$ forces a positive digit at $K$.
If it were $1$, complementing the remaining digits below $K$
by $d\mapsto2-d$ would give targets $(P(H+1)-50,H-3)$,
excluded by Lemma~\ref{lem:band}. With a $2$ there instead,
the same complement gives exactly $\mathcal W_r(H+1)$.
All these last substitutions are reversible.

\subsection*{A path with a partially constrained suffix}
We give the induction that forces the inner block. Use an integral
path of length $q$ with $v_1=2$, $v_2=v_3$, $\sum_{i=1}^q v_i d_i=50$,
$\Delta_i\le1$ throughout and $|\Delta_i|\le1$ for $i<a$.
For $q\ge15$, $a\ge10$ and $g(q)\le a+1$ its endpoint cannot be
negative. Indeed, for $q\ge20$ reflection $v\mapsto-v$ would give a
positive endpoint and positive corrections in the final window,
since the reflected steps are at least $-1$. Lemma~\ref{lem:anchor}(c)
applies as $a\ge g(q)-1\ge13$. The smaller cases are checked below.
Under the same prefix hypotheses, successively deleting zero endpoints shows that a nondecreasing
suffix starting at or beyond position $15$ and ending nonpositively
vanishes throughout.

We claim that for $r\ge6$, $H=T_{r-1}$, $K=T_r$,
$T_{r-2}\le a\le H\le q\le K$ and $g(q)\le a+1$, one has
\begin{equation}\label{eq:triangular-end}
 v_H>0,\qquad v_i=0\quad(H<i\le q)
\end{equation}
provided the steps satisfy
\[
 \Delta_i\le0\quad(a\le i<H),\qquad
 H<j<q,\ \Delta_j\le-2\ \Longrightarrow\
 \Delta_H<0\ \text{ and }\ \Delta_i\le0\quad(a\le i<j).
\]
No lower bound on $\Delta_i$ is imposed beyond the ordinary prefix.

For completeness, all finite endpoint checks use digits
$1-\Delta_i$ on $I_q$ with targets
$(P(q)-50+s u_q,q-4+s)$ for $s=v_q$.
Nonnegativity and the bound of $u_{q-1}$ per digit unit imply
$-1\le s\le2q$ by \eqref{eq:descent-growth}. Read the positions
downwards, trying each digit from zero through the remaining digit
sum, capped at two for $i<10$. Reject negative residuals and require
both residuals to vanish at the end. This gives no words for
$s=-1$ at $15\le q\le21$ or $s=0$ at $q=15$.
For $16\le q\le21$ and $1\le s\le2q$ it also gives none when a digit
at least three at $j>15$ requires positive digits throughout $[15,j)$
and at least two at $15$. These checks prove \eqref{eq:triangular-end}
for $r=6$ by stripping terminal zeros.

Here is the induction step. For $r>6$ strip terminal zeros while $q>H$.
At $q=H$ a nonpositive endpoint would force the suffix from $a$ to vanish,
leaving an ordinary path of length $a$, contrary to
Lemma~\ref{lem:anchor}(a). Otherwise suppose $q>H$ and $v_q>0$.
Lemma~\ref{lem:anchor}(c) gives a last nonpositive correction at
$p\ge g(q)$. The final-window recurrence gives $p<q$ and
$\Delta_p\le-2$, hence $p\ge a$. Eliminating positions $q$ down
through $p+1$ preserves the dot product and leaves, for $i\le p$,
\[
 w_i=v_i+\sum_{\substack{p<j\le q\\g(j)\le i}}\rho_j,\qquad
 w_p=\rho_p\le0,\qquad
 w_i-w_{i+1}=\Delta_i-\sum_{\substack{p<j\le q\\g(j)=i+1}}\rho_j
 \quad(i<p).
\]
All corrections in these sums are positive. The residual agrees with
$v$ through $a'=g(p+1)-1$. For $a'\le i<g(q)$ we have $w_i-w_{i+1}<\Delta_i$,
since $g(p+1),\ldots,g(q)$ visit every integer from $a'+1$ to $g(q)$.
The extra conditions make $w$ nondecreasing on $[a,p]$.
Write $H'=T_{r-2}$. We have $p\ge a\ge H'\ge15$,
$a'\ge T_{r-3}\ge10$ and $g(p)\le\min(a,a')+1$ by monotonicity.
The endpoint argument with ordinary prefix $\min(a,a')$ therefore
gives $w_i=0$ for $a\le i\le p$. This forces $p\le H$, since
$p>H$ would imply $w_H-w_{H+1}\le\Delta_H<0$.

Since $a\le p\le H$, we have $a'\le H'$ and $g(a)\le a'+1$.
The residual through $a$ satisfies the hypotheses one level lower.
Indeed $g(q)>H'$ gives nonpositive steps on
$[a',H')$. A residual step at most $-2$ at $H'<j<a$ must have
$j<g(q)$, since the old step was ordinary. Thus $q\ge H+3$.
Both $H+1$ and $H+2$ then lie in $(p,q]$ and have guide $H'+1$.
Their two positive corrections force a strictly negative step at
$H'$, and all steps from $a'$ up to $j$ are nonpositive.
Induction gives $w_{H'}>0$ followed by zeros through $a$.
If $a=H'$ this contradicts $w_a=0$. Otherwise the step at $H'$
decreased strictly from at most one, again a contradiction.
This proves \eqref{eq:triangular-end}.

\subsection*{Forcing the pivot}
For a word in $\mathcal W_r(z)$ put $t_i=1-e_i$ on $I_K$ and
$t_0=t_2=0$. Define
\[
 v_i=2-\sum_{j<i}t_j+\max(i-z,0).
\]
The two target equations give $v_K=1$ and $\sum v_i d_i=50$.
The steps are $t_i$ before $z$ and $t_i-1$ thereafter.
For $r\ge6$ use the same last interruption at $p$, now with
$q=K$, $g(q)=H$ and ordinary prefix through $z$. We get
$p\ge z$, $\Delta_p=-2$ and $\rho_{p+1}=1$.
Since all later steps are at least $-2$, the recurrence forces every
later correction to be one and every later step to be $-1$.

Since $g(z)\le g(p)\le g(p+1)=a'+1$, the endpoint argument
makes the residual vanish on $[z,p]$. Its
restriction through $z$ satisfies \eqref{eq:triangular-end} at level
$r$ with $a'=g(p+1)-1\in[T_{r-2},H]$. Each step on $[a',H)$ is strictly smaller than its original value.
The steps at or above $H$ are unchanged, so the extra conditions hold. Thus $z>H$ and the step at $H$ is positive, hence
one. All subsequent steps before $p$ vanish. Translating back to
$e_i$ gives exactly the block of Lemma~\ref{lem:word-recursion}.
For $r=5$ the two-target subtraction test gives $0,3,3,3,2$ words
at $z=10,\ldots,14$, respectively, precisely the extensions of the
three roots. The formal checks are \lean{CGGap.start\_fork},
\lean{CGGap.wedge\_law} and \lean{CGGap.fork\_step\_iff}.

\end{document}